\documentclass[twocolumn,chicago,numberedappendix]{openjournal}

\usepackage{amsmath}
\usepackage{booktabs}
\usepackage[colorlinks=true,linkcolor=blue,citecolor=blue,urlcolor=blue]{hyperref}

\newcommand{\Nall}{57}
\newcommand{\Nin}{51}
\newcommand{\Nfid}{48}
\newcommand{\NnoLMC}{40}
\newcommand{\Ncl}{11}
\newcommand{\Nuntied}{10}
\newcommand{\rmedfid}{80.0}

\newcommand{\NdP}{54}

\newcommand{\rhors}{-0.52}
\newcommand{\frmed}{14}
\newcommand{\fsigtwo}{11}
\newcommand{\fMind}{18}
\newcommand{\fMfid}{13}
\newcommand{\Mfid}{1.24}
\newcommand{\Mfiderr}{0.16}
\newcommand{\Mfiderrtot}{0.19}
\newcommand{\Mfiderrboot}{1.50}
\newcommand{\Mfiderrbmc}{1.60}

\newcommand{\MnoLMCcorr}{1.50}
\newcommand{\MnoLMCcorrerr}{0.19}

\newcommand{\dCfid}{+0.4}
\newcommand{\dDfid}{-9.0}
\newcommand{\maxdABCD}{9}

\newcommand{\medfracevthree}{5}
\newcommand{\medevt}{12}
\newcommand{\NMC}{4000}

\newcommand{\Ncommon}{41}
\newcommand{\Nsigdiff}{28}
\newcommand{\Nframefive}{25}
\newcommand{\dvrframemin}{-13}
\newcommand{\dvrframemax}{+11}
\newcommand{\NMVbad}{12}
\newcommand{\MRWpub}{12.09}
\newcommand{\MRWpuberr}{1.63}

\newcommand{\dMframe}{+1}
\newcommand{\LeoIvtold}{75}
\newcommand{\LeoIvt}{9}
\newcommand{\LeoIvthree}{170}
\newcommand{\LeoIvthreeold}{190}
\newcommand{\dChcommon}{+4}
\newcommand{\dChdist}{-3.4}
\newcommand{\dChpm}{+1.5}
\newcommand{\dChvlos}{-2.1}
\newcommand{\RWonlylist}{Horologium~II, Pisces~II, and Reticulum~III}

\newcommand{\NnotRW}{10}
\newcommand{\notRWlist}{Bo\"otes~III, Bo\"otes~V, Centaurus~I, DELVE~2, Eridanus~IV, Leo~VI, Pegasus~IV, Pictor~II, Ursa~Major~III, and Virgo~IV}
\newcommand{\MKWrepro}{9.91}

\newcommand{\dMrecal}{22}

\newcommand{\MKWreproerr}{1.34}
\newcommand{\dMKWrepro}{-0.5}
\newcommand{\TucIIIvtrecon}{55}
\newcommand{\vDraDESI}{-290.62\pm0.80}
\newcommand{\vDradP}{-292.0\pm0.3}
\newcommand{\vSexDESI}{225.04\pm0.98}
\newcommand{\vSexdP}{224.5\pm0.3}
\newcommand{\nsigDra}{1.6}
\newcommand{\nsigSex}{0.5}
\newcommand{\dMdesi}{<0.1}

\newcommand{\dMJmin}{-2}
\newcommand{\dMJmax}{+5}
\newcommand{\rJ}{29}
\newcommand{\nsigDESI}{0.2}
\newcommand{\Nlitsel}{22}
\newcommand{\Nlitextra}{6}
\newcommand{\Nlitonesig}{12}
\newcommand{\Nlittwosig}{17}

\newcommand{\MRCJiao}{0.17}
\newcommand{\MRCOu}{0.16}
\newcommand{\nsigRCCautun}{0.6}
\newcommand{\nsigRCKarukes}{1.6}
\newcommand{\nsigRCZhou}{2.0}

\newcommand{\nsCallinghambj}{0.3}
\newcommand{\nsLica}{0.0}
\newcommand{\nsSlizewskicc}{0.1}
\newcommand{\nsPostibj}{0.4}
\newcommand{\nsEadiebj}{2.5}
\newcommand{\nsSuncd}{0.4}
\newcommand{\nsCorreaMagnuscc}{0.2}
\newcommand{\nsLicf}{0.8}
\newcommand{\nsVasilievcb}{2.1}
\newcommand{\nsKoposovcd}{1.3}
\newcommand{\nsIbatace}{0.6}

\newcommand{\nsHattoricb}{2.6}

\newcommand{\nsBirdcc}{2.3}
\newcommand{\nsRochece}{2.5}

\newcommand{\dMDtwo}{+5}
\newcommand{\errNhundred}{12}
\newcommand{\errNtwohundred}{10}
\newcommand{\errNfid}{15}

\newcommand{\DLMCpar}{46.7\pm2.3}
\newcommand{\vthreeLMC}{320}
\newcommand{\vthreeLMCparmin}{294}
\newcommand{\vthreeLMCparmax}{301}
\newcommand{\dMClmcmin}{-0.6}
\newcommand{\dMClmcmax}{-0.5}
\newcommand{\dMFlmcmin}{-2.6}
\newcommand{\dMFlmcmax}{-1.9}
\newcommand{\dMDEBtwo}{-5}
\newcommand{\dMDEBfive}{-13}
\newcommand{\evAqrIII}{94}
\newcommand{\evLMiI}{131}
\newcommand{\evomitmin}{77}
\newcommand{\evomitmax}{237}
\newcommand{\vPscII}{642}
\newcommand{\evPscII}{237}
\newcommand{\evmaxfid}{48}
\newcommand{\dMomitnew}{+5}
\newcommand{\dMomitall}{+27}
\newcommand{\evTucV}{20}
\newcommand{\evPicII}{19}
\newcommand{\cprime}{1.608}
\newcommand{\ecprime}{0.014}
\newcommand{\cmsun}{3.74}
\newcommand{\ecmsun}{0.03}
\newcommand{\scatfid}{8.0}
\newcommand{\scatbs}{7.8}
\newcommand{\escatbs}{1.1}
\newcommand{\cprimeall}{1.232}
\newcommand{\ecprimeall}{0.013}
\newcommand{\scatall}{7.4}
\newcommand{\cratio}{1.31}

\newcommand{\sampscat}{13.8}
\newcommand{\nsubmin}{213}
\newcommand{\nsubmax}{604}
\newcommand{\nreal}{500}
\newcommand{\flmc}{1.211}
\newcommand{\flmcmin}{1.05}
\newcommand{\flmcmax}{1.44}
\newcommand{\eflmc}{0.084}
\newcommand{\sdflmc}{0.17}
\newcommand{\peakone}{1.44}
\newcommand{\peaktwo}{1.21}
\newcommand{\preone}{1.03}
\newcommand{\pretwo}{0.91}
\newcommand{\cprimecl}{1.607}
\newcommand{\ecprimecl}{0.015}
\newcommand{\scatcl}{8.7}
\newcommand{\flmccl}{1.128}
\newcommand{\Msun}{M_\odot}
\newcommand{\kms}{\mathrm{km\,s^{-1}}}
\newcommand{\Mvir}{M_{\rm 200c}}
\newcommand{\sigthree}{\sigma^2_{\rm 3D}}

\shorttitle{Updated estimate of the MW virial mass from satellite kinematics}
\shortauthors{Kravtsov}

\makeatletter
\def\frontmatter@title@below{\vspace*{-2.63\baselineskip}\vspace*{0.25in}}
\makeatother

\begin{document}

\title{Updated estimate of the Milky Way virial mass\\ from dwarf galaxy satellite kinematics}

\author{Andrey Kravtsov$^{1,2,3,\star}$}
\affiliation{$^1$Department of Astronomy \& Astrophysics, The University of Chicago, Chicago, IL 60637 USA}
\affiliation{$^2$Kavli Institute for Cosmological Physics, The University of Chicago, Chicago, IL 60637 USA}
\affiliation{$^3$Enrico Fermi Institute, The University of Chicago, Chicago, IL 60637 USA}
\thanks{$^\star$\href{mailto:kravtsov@uchicago.edu}{kravtsov@uchicago.edu}}

\begin{abstract}
We recompute the virial mass estimate of the Milky Way using kinematics of its satellite galaxies, using the virial mass estimator proposed in Kravtsov \& Winney (2024) recalibrated to match the radial distance distribution of observed satellite samples and to better account for the dynamical effect of the Large Magellanic Cloud (LMC). We also use updated Galactocentric positions and 3D velocities of the MW satellites using homogeneous systemic line-of-sight velocities and proper motions (PMs) derived by \citet{delPino26} from Gaia DR4, whose uncertainties are typically 3.3 times smaller than those from DR3. Our fiducial sample consists of \Nfid\ confirmed dwarf galaxies within 300\,kpc, for which the mass estimate is $\Mvir=\Mfid\pm\Mfiderr\times10^{12}\,\Msun$, or $\pm\Mfiderrtot\times10^{12}\,\Msun$ including the intrinsic scatter of the mass estimator.  The error budget is dominated by the finite number of satellites and by uncertainty of the LMC correction, rather than by the distance and velocity measurement errors. We show that the estimated virial mass is robust to changes in the satellite sample definition, and to removal of the satellites that were likely brought by the LMC. The estimate is consistent with previous estimates of the virial mass using satellite kinematics and with the recent independent estimate from DESI DR2 halo stars kinematics, but is in tension with some of the previous mass estimates based on halo stars, globular clusters, stellar streams, and rotation curve.
\end{abstract}


\section{Introduction}
\label{sec:intro}

The Milky Way (MW) galaxy plays a unique role in our efforts to understand galaxy formation \citep[e.g.,][]{Freeman02,BlandHawthorn16}, because it provides an unparalleled detailed view of the full six-dimensional phase-space structure of its stellar component. Combined with the age and chemical abundance measurements of the stars, this makes it possible to reconstruct the orbits of its constituents and to recover its assembly history \citep{Ivezic12,Helmi20,DeasonBelokurov24}. 

Astrometry from the Gaia mission has transformed the studies of the Milky Way structure and assembly history by providing proper motions (PMs) and parallaxes for more than a billion stars \citep{Brown21}. Many of these applications, as well as the interpretation of the MW and its satellite system in the cosmological context \citep{Bullock17,Simon19}, crucially depend on the total mass of its dark matter halo \citep[see][for a review]{Wang20}.

The virial mass of the MW has been estimated with a wide variety of tracers and methods \citep[see][for reviews]{BlandHawthorn16,Wang20}. Recently, Gaia satellite data have enabled the use of 6D phase-space information for different tracers in the Milky Way disk and outer halo. The virial mass estimate based on such traces include the use of satellite galaxies \citep{Patel18,Callingham19,Li20,Fritz20}, globular clusters  \citep{PostiHelmi19,Vasiliev19,Watkins19,EadieJuric19}, stellar streams \citep{Vasiliev21,Koposov23,Ibata24}, and halo stars \citep{Deason19,Deason21,Shen22,Bird22,Roche24,DESI26}. 

The estimates based on these outer-halo tracers have converged considerably, with most recent values in the range $\approx(0.7$--$1.3)\times10^{12}\,\Msun$ and typical quoted uncertainties of 10--30\%. Nevertheless, estimates with similar formal precision still differ by more than their quoted uncertainties: for example, $\approx0.6$--$0.8\times10^{12}\,\Msun$ from some stream and halo-star analyses \citep{Vasiliev21,Koposov23,Roche24} versus $\approx1.2\times10^{12}\,\Msun$ from satellites and the DESI DR2 halo stars \citep{Callingham19,Li20,DESI26}. Rotation curve based estimates remain discrepant in both directions. Fits with conventional halo models give values consistent with the outer-halo tracers \citep{Cautun20}, whereas fits to the declining rotation curve measured with Gaia DR3 give masses as low as $\approx2\times10^{11}\,\Msun$ \citep{Jiao23,Ou24}. 

Part of the remaining variance among virial mass estimates reflects different mass definitions and methods of extrapolation of the mass estimates to the virial radius, and part reflects systematic effects that most methods do not model. The most important of these is the departure from equilibrium induced by the recent passage of the massive LMC, which can bias equilibrium mass estimates by tens of per cent \citep{Erkal20,Deason21,Vasiliev21,CorreaMagnus22}.

\citet[][hereafter KW24]{KW24} showed that the passage of an LMC-mass satellite near its pericenter shifts the 3D velocity distribution of the other satellites towards higher velocities and their radial distribution towards smaller distances. The opposite responses of these two quantities motivated the following virial mass estimator,
\begin{equation}
\Mvir^{\rm est} = c\, r_{\rm med}\, \sigthree,
\label{eq:est}
\end{equation}
where $r_{\rm med}$ is the median halocentric distance (in kpc) of the satellites within $r_{\max}=300\,\rm kpc$. The quantity $\sigthree$ is the variance (in $\mathrm{km^2\,s^{-2}}$) of their 3D velocities taken with the sign of their radial velocity, $v_r/|v_r|$.\footnote{In other words, the variance of 3D velocities is computed with each velocity carrying the sign of the corresponding radial velocity, not just the variance of the absolute values of $v_{\rm 3D}$. This variance measures the width of the 3D velocity distribution of satellite galaxies shown in Figure~\ref{fig:rv} below.} The coefficient $c=2.85\pm 0.03\,\times10^5\,\Msun$ was calibrated with the 32 MW-sized halos from the Caterpillar simulation suite \citep{Griffen16}. These simulations were also used to calibrate the correction to the mass estimate due to the effect of recent pericenter passage by the LMC on the satellite kinematics. 

KW24 showed that this estimator has a scatter of $s\approx 8\%$ around the true $\Mvir$, and it is biased high by only $\approx 10-15\%$ during and after the pericentric passage of an LMC analog. 
The attractive features of using this estimator are that it provides a way to estimate MW's virial mass largely independent of other methods, which usually rely on the extrapolation of the mass constraint out to the virial radius. It also does not assume a dynamical equilibrium per se, but rather reflects the tight empirical correlation of the true $\Mvir$ with $r_{\rm med}$ and $\sigma_{\rm 3D}$, defined as described above, exhibited by the MW-sized halos formed in the $\Lambda$CDM cosmology.  

Applying the estimator to the MW satellites with the 3D velocities derived using available radial velocity and proper motions from Gaia DR3 data compiled by \citet[][hereafter RW22]{RW22}, KW24 obtained $\Mvir=9.96\pm1.45\times10^{11}\,\Msun$. However, as we discuss below, the tangential and radial velocities in the compilation of RW22 were
computed in inconsistent solar frames. Although the effect of this inconsistency on the mass estimate turned out to be relatively small, it is not entirely negligible. Moreover, KW24 used the virial mass estimator was calibrated using all resolved subhalos within 300 kpc of the host halo, which have a radial distribution different from the radial distribution of the satellites in the RW22 sample. This could have biased the estimate and thus motivates an updated estimate of the virial mass with the properly calibrated estimator. 

Another motivation for an updated estimate is provided by the availability of much more accurate estimates of proper motions of the MW satellites provided by the fourth Gaia data release (DR4). Recently, \citet{delPino26} derived the systemic PMs of 63 Local Group dwarf galaxies from DR4, showing that the total uncertainties of these PMs, which include the systematic errors, have a median of $19\,\mu{\rm as\,yr^{-1}}$ and are 3.3 times smaller than those obtained from DR3 with the same method. That work also provides homogeneous systemic line-of-sight velocities for 54 of the galaxies, compiled from published spectroscopic catalogs. 

In this paper, we present an updated estimate of the MW virial mass using the KW24 estimator with improved measurements of PMs and radial velocities and discuss how this estimate compares to other recent estimates. The paper is organized as follows. We describe the data set and measurements used for the updated virial mass estimate in Section~\ref{sec:data} and describe the adopted reference frame, galaxy samples used, and details of the mass estimate method in Section~\ref{sec:methods}. We present the results of the analysis in Section~\ref{sec:results} and comparisons with other recent MW virial mass estimates, as well as systematic effects and caveats, in Section~\ref{sec:sys}. We summarize the results and conclusions and discuss prospectrs for future mass estimates using this method in Section~\ref{sec:summary}.

\section{Data}
\label{sec:data}

We adopt the systemic PMs corrected for the offset of the reference frame, $(\mu_{\alpha*},\mu_\delta)$, from Table~A.1 of \citet{delPino26}, together with their total uncertainties and correlation coefficients $\rho$. From the same table we adopt the systemic line-of-sight velocities $v_{\rm los}$ and their uncertainties. The sky positions, heliocentric distances, and distance-modulus uncertainties are taken from the Local Volume Database \citep[LVDB;][]{Pace25}, which is also the source of the distances adopted by \citet{delPino26}. The DR4 analysis thus updates the PMs and $v_{\rm los}$, but not the distances.

For Carina, the current LVDB distance (103.7\,kpc) differs from the value listed by \citet{delPino26}, and we adopt the latter (106\,kpc). For Sagittarius~II and Ursa~Major~III, which are listed among the star clusters of the LVDB, we take the positions and distances from that catalog.

Of the 63 objects of \citet{delPino26}, \NdP\ have a systemic $v_{\rm los}$ and hence a full 3D velocity. Four objects within 300\,kpc lack a $v_{\rm los}$ and are excluded: Bo\"otes~IV, Cetus~II, Draco~III, and Pictor~I, as is Eridanus~VI, a faint satellite discovered in Euclid DR1 at a heliocentric distance of $211^{+20}_{-17}$\,kpc \citep{Pai26}, which has neither a systemic PM nor a $v_{\rm los}$. 

The Magellanic Clouds and the Sagittarius dSph are not part of the DR4 sample, since they extend over several degrees on the sky. In the samples that include them (Section~\ref{sec:samples}), we take their positions, distances, PMs, and $v_{\rm los}$ from the LVDB. The PMs are those of \citet{Kallivayalil13} for the LMC, \citet{Zivick18} for the SMC, and \citet{An24} for Sagittarius. For the LMC, the LVDB distance is the eclipsing-binary distance of 49.59\,kpc \citep{Pietrzynski19}. The mean DR4 parallax of the LMC, $21.5\pm1.0\,\mu$as \citep{GaiaLMC26}, corresponds to $\DLMCpar$\,kpc. Adopting this distance, or that of the parallax of the LMC kinematic centre, would decrease the 3D velocity of the LMC from \vthreeLMC\ to \vthreeLMCparmin--$\vthreeLMCparmax\,\kms$. It would change the estimates of samples C and F (Section~\ref{sec:samples}), the only ones that include the LMC, by $\dMClmcmin$ to $\dMClmcmax\%$ and by $\dMFlmcmin$ to $\dMFlmcmax\%$, respectively.

We also include Virgo~IV, a dwarf galaxy discovered by \citet{Wechsler26} in the direction of the leading arm of the Sagittarius stream. It has an RR~Lyrae distance modulus of $18.74\pm 0.15$ ($D=56.0\pm 3.9$\,kpc), a systemic PM from Gaia DR4 of $(\mu_{\alpha*},\mu_\delta)=(-0.29\pm0.02,-1.12\pm0.01)$\,mas\,yr$^{-1}$, whose statistical uncertainties we combine in quadrature with the 0.008\,mas\,yr$^{-1}$ allowance for systematic errors adopted by those authors, a systemic $v_{\rm los}=162.2^{+1.9}_{-1.5}\,\kms$ measured with DESI (see their Table~1). The large size, low surface brightness, metallicity spread, and velocity dispersion of this satellite strongly indicate that it is a dwarf galaxy, although the dispersion is detected only at $2.5\sigma$. Its systemic velocity and PM imply an orbit that counter-rotates with respect to Sagittarius, which disfavors an origin as Sagittarius debris \citep{Wechsler26}. We therefore treat it as a confirmed galaxy and include it in the fiducial sample.

Two confirmed galaxies with 3D velocities listed in the LVDB are not in the DR4 table of \citet{delPino26}, but have precise pre-DR4 PMs. These are Tucana~V, with the PM of \citet{Battaglia22} and the $v_{\rm los}$ of \citet{Hansen24}, and the LMC satellite Pictor~II, with the PM and $v_{\rm los}$ of \citet{Pace25b}. We add the DR3 systematic floor of 0.023\,mas\,yr$^{-1}$ \citep{Pace22} in quadrature to their statistical PM uncertainties. Their 3D velocities then have uncertainties of $\evTucV$ and $\evPicII\,\kms$, comparable to those of the DR4 satellites, and we include both in the fiducial sample. With these three additions, our sample contains \Nall\ objects with 3D velocities.

The sample excludes five other confirmed galaxies within 300\,kpc whose 3D velocities are too uncertain. Two of them were discovered or confirmed recently: Aquarius~III \citep{Cerny25} and Leo~Minor~I \citep{Cerny26b}. Leo~Minor~I was not recovered from DR4 by \citet{delPino26}, and Aquarius~III is not in their sample. Their pre-DR4 PMs have uncertainties of 0.25 and 0.37\,mas\,yr$^{-1}$, which at $\approx85$\,kpc correspond to $v_{\rm 3D}$ uncertainties of $\evAqrIII$ and $\evLMiI\,\kms$, compared with at most $\evmaxfid\,\kms$ for the satellites in our fiducial sample. The other three are Pisces~II, Pegasus~III, and Reticulum~III, whose pre-DR4 PMs give $v_{\rm 3D}$ uncertainties of \evomitmin--$\evomitmax\,\kms$; for Pisces~II, $v_{\rm 3D}=\vPscII\pm\evPscII\,\kms$, well above the escape velocity.

Such large errors bias $\sigthree$ upwards, because the measurement noise adds in quadrature to the intrinsic spread of velocities. Adding Aquarius~III and Leo~Minor~I to the fiducial sample would increase the estimate by $\dMomitnew\%$, and adding all five by $\dMomitall\%$, mostly because of this bias.

Several other recently discovered satellites within 300\,kpc lack part of the required data:  Carina~IV \citep{Tan26}, Bo\"otes~VI and Draco~III \citep{Smith26}, Virgo~III, Pictor~I, Bo\"otes~IV, and Horologium~II, Cetus~III, DELVE~8/Gemini~I, Sextans~II, Phoenix~III, Virgo~I, Virgo~II, and Aquarius~IV, Eridanus~VI.
Finally, we do not include the ultra-faint compact satellites with kinematics from \citet{Cerny26a}, which are mostly of ambiguous nature and may be star clusters.

%---------------------------
\subsection{Galaxy samples}
\label{sec:samples}
%----------------------------

We consider six samples in the estimates of the virial mass selected among galaxies listed in Table~\ref{app:table}.

Sample A includes all the objects of \citet{delPino26} with a $v_{\rm los}$ and $r<300$\,kpc, plus Virgo~IV, Tucana~V, and Pictor~II (\Nin\ objects). The {\it fiducial} sample B includes objects in sample A, except for the three objects that the LVDB does not classify as confirmed galaxies: Tucana~III, Sagittarius~II, and Ursa~Major~III (\Nfid\ objects). Sample C is the fiducial sample B plus the LMC, SMC, and Sagittarius dSph. Sample D is the fiducial sample B without the eight probable satellites of the LMC identified in the LVDB: Carina~II, Carina~III, DELVE~2, Horologium~I, Hydrus~I, Phoenix~II, Pictor~II, and Reticulum~II (\NnoLMC\ objects). Sample E includes only the classical satellites of sample B, defined as those with $M_V<-8$ (\Ncl\ objects). Finally, sample F includes the classical satellites of Sample E plus the LMC, SMC, and Sagittarius dSph.

%------------------
\section{Methods}
\label{sec:methods}
%------------------

\subsection{Galactocentric positions and velocities}

We transform the heliocentric phase-space coordinates to the Galactocentric frame of Astropy \citep{Astropy22}, which is also the frame used by \citet{delPino26}. This frame adopts a distance of the Sun from the Galactic center of $R_0=8.122$\,kpc \citep{GRAVITY18}, a height above the midplane of 20.8\,pc, and a solar velocity of $(12.9,245.6,7.78)\,\kms$ \citep{Drimmel18}. For each object we compute the Galactocentric distance $r$, the radial velocity $v_r=\mathbf{v}\cdot\mathbf{r}/r$, the total velocity $v_{\rm 3D}=|\mathbf{v}|$, and the tangential velocity $v_t=(v_{\rm 3D}^2-v_r^2)^{1/2}$.

We propagate the uncertainties with \NMC\ Monte Carlo realizations per object. In each realization, we draw the distance modulus from a Gaussian with the LVDB uncertainty, the two PM components from a bivariate Gaussian with the total covariance of \citet{delPino26}, and $v_{\rm los}$ from a Gaussian. 

The resulting values, together with the adopted distances and their uncertainties, are listed in Table~\ref{tab:sats} of Appendix~\ref{app:table}. With the DR4 PMs, the median fractional uncertainty of $v_{\rm 3D}$ is \medfracevthree\%, and the median uncertainty of $v_t$ is $\medevt\,\kms$. For most satellites, the uncertainty of $v_t$ is now dominated by the uncertainty of the distance rather than of the PM.

\subsection{Calibration of the estimator}
\label{sec:calib}

The product $r_{\rm med}\sigthree$ is not invariant to the radial distribution of the tracers. KW24 calibrated equation~(\ref{eq:est}) on all the subhalos within 300\,kpc of each host whose model galaxies have stellar masses $M_\star>100\,\Msun$ with the median distance to the halo center of $\approx 100-130$ kpc. The galaxy sample, by contrast, has a median distance of only \rmedfid\,kpc, and includes ultra-faint dwarf galaxies, which are incomplete within 300 kpc. We therefore recalibrate the estimator on simulated samples that match the observed radial distribution of the samples that are used to estimate the virial mass.

For each of the 32 MW-sized host halos in the Caterpillar suite at $z=0$, we select the subhalos with $M_\star>100\,\Msun$ and $r<300$\,kpc (\nsubmin--\nsubmax\ per host), where stellar mass is estimated using the galaxy formation model of \citet{Kravtsov22}. We then draw \nreal\ sets of \Nfid\ distances from the distance distribution of the fiducial MW sample (sample B defined in \S~\ref{sec:data}), smoothed with the bootstrap procedure of KW24. For each set, we select the subhalos closest in distance to the drawn values, using each subhalo at most once. We evaluate the estimator for each matched realization, average it over the realizations, and calibrate the normalization $c^\prime=\langle\Mvir^{\rm true}/\Mvir^{\rm est}\rangle$ over the 32 host halos, as in KW24. 

The matched calibration gives $c'=\cprime\pm\ecprime$, or $c=\cmsun\pm\ecmsun\times10^5\,\Msun$, with an intrinsic host-to-host scatter of \scatfid\% (\scatbs$\pm$\escatbs\% from a bootstrap over the hosts). The same procedure applied to all subhalos within 300\,kpc gives $c'=\cprimeall\pm\ecprimeall$ (scatter \scatall\%), close to the KW24 value. Matching therefore increases the coefficient by a factor of \cratio. This is because the satellites at the smaller distances of the observed sample have lower $r_{\rm med}\sigthree$ for the same halo mass: $\sigthree$ decreases outwards much more slowly than $r_{\rm med}$ increases. The scatter of the estimate between matched realizations of a single host, \sampscat\%, agrees with the bootstrap uncertainty of the MW estimate (Section~\ref{sec:results}). This shows that the latter correctly captures the sampling noise of a sample of \Nfid\ satellites.

\begin{figure}[t]
\centering
\includegraphics[width=\columnwidth]{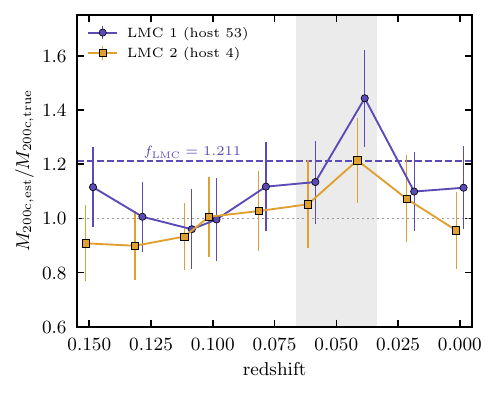}
\caption{Ratio of the estimated to the true $\Mvir$ for the two Caterpillar hosts with LMC analogs, as a function of redshift. The estimator is evaluated on subhalo samples matched to the fiducial MW sample in size and distance distribution. Points are the means over \nreal\ matched realizations, and error bars show the scatter of a single realization. The LMC analogs reach their pericenters at $z\approx0.04$--0.05. The shaded region marks the redshifts used to derive the LMC correction, and the dashed line its value, $f_{\rm LMC}=\flmc$.}
\label{fig:lmccal}
\end{figure}

\begin{figure}[t]
\centering
\includegraphics[width=\columnwidth]{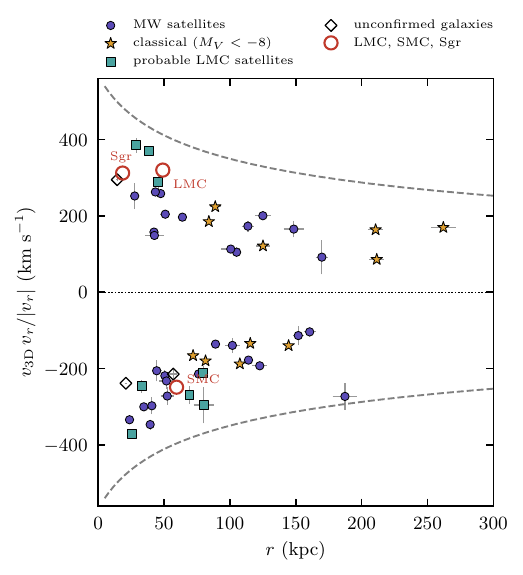}
\caption{Galactocentric distances and 3D velocities of the MW satellites, taken with the sign of their radial velocity and computed from the Gaia DR4 systemic PMs of \citet{delPino26}. This is the quantity whose variance enters equation~(\ref{eq:est}); KW24 show the same plane in their Fig.~5. Error bars show the 68\% intervals of the Monte Carlo realizations and are smaller than the symbols for most objects. Open red circles show the LMC, SMC, and Sagittarius dSph, which are not in the DR4 sample. For reference, dashed lines show the escape velocity of an NFW halo with $\Mvir=\Mfid\times10^{12}\,\Msun$ and concentration $c_{200}=10$.}
\label{fig:rv}
\end{figure}

We recalibrate the LMC correction in the same way. Figure~\ref{fig:lmccal} shows the ratio of the matched estimate to the true mass for the two hosts with LMC analogs between $z=0.15$ and $z=0$. Before the passage ($z\ge0.11$), the mean ratios are \preone\ and \pretwo, consistent with an unbiased estimator within the intrinsic scatter. Near the pericenter, at $z=0.04$, the estimate is biased high by factors of \peakone\ and \peaktwo. In the matched samples $r_{\rm med}$ is fixed by the observed distance distribution, so the contraction of the satellite distribution during the passage no longer compensates the increase of $\sigthree$, as it did in KW24. We adopt as the correction the mean ratio of both hosts at two snapshots at $z=0.04-0.05$, which corresponds to the present state of the MW--LMC system shortly after the pericenter: $f_{\rm LMC}=\flmc\pm\eflmc$. The individual values range from \flmcmin\ to \flmcmax, and the uncertainty is the error of the mean of the six values.

The calibration depends on the distance distribution and the size of the sample. For the classical satellites (sample E in Section~\ref{sec:samples}), the matched calibration gives $c'=\cprimecl\pm\ecprimecl$ (scatter \scatcl\%) and $f_{\rm LMC}=\flmccl$. The coefficient is thus nearly identical to that of the fiducial sample, despite the very different median distance. For the other samples, whose distance distributions are close to the fiducial one, we use the fiducial calibration.

\begin{figure*}[t]
\centering
\includegraphics[width=0.85\textwidth]{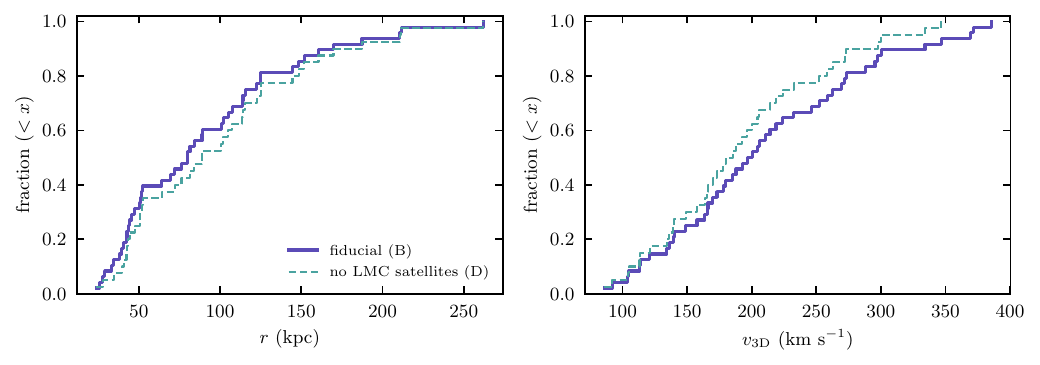}
\caption{Cumulative distributions of the Galactocentric distances (left) and 3D velocities (right) of the satellites within 300\,kpc. The solid line shows the fiducial sample (B), and the dashed line the same sample without the probable satellites of the LMC (D).}
\label{fig:cdf}
\end{figure*}

\begin{table*}[t]
\centering
\caption{Halo mass estimates for different samples of MW satellites }
\label{tab:mass}
\begin{tabular}{lcccccc}
\toprule
Sample & $N$ & $r_{\rm med}$ & $\sigma_{\rm 3D}$ & $M_{\rm 200c}$ & $\delta_{\rm boot}$ & distribution percentiles \\
 & & [kpc] & [km\,s$^{-1}$] & $10^{11}\,\Msun$& & 16/50/84 \\
\midrule
A: all, $r<300$\,kpc & 51 & 76.3 & 225.5 & $11.98\pm1.63$ & 1.56 & 9.85/11.54/13.12 \\
B: confirmed galaxies (fiducial) & 48 & 80.0 & 224.1 & $12.40\pm1.60$ & 1.50 & 10.49/12.04/13.60 \\
C: B + LMC, SMC, Sgr & 51 & 76.3 & 229.9 & $12.45\pm1.61$ & 1.53 & 10.35/11.99/13.56 \\
D: B without LMC satellites & 40 & 89.0 & 202.7 & $11.29\pm1.55$ & 1.46 & 9.86/11.29/12.84 \\
E: classical ($M_V<-8$) & 11 & 115.5 & 171.2 & $11.22\pm2.25$ & 2.20 & 8.49/10.38/12.16 \\
F: E + LMC, SMC, Sgr & 14 & 98.3 & 203.3 & $13.45\pm2.30$ & 2.22 & 10.50/12.61/14.72 \\
\bottomrule
\end{tabular}

\end{table*}

%====================
\section{Results}
\label{sec:results}
%=====================

Figure~\ref{fig:rv} shows the satellites in the plane of Galactocentric distance and signed 3D velocity. The distribution is similar to that of KW24 (their Fig.~5), with a clear excess of high-velocity satellites at $r\lesssim50$\,kpc. Many of these satellites are probable members of the LMC system.

Figure~\ref{fig:cdf} shows the cumulative distributions of $r$ and $v_{\rm 3D}$ for the fiducial sample, and for the same sample without the probable LMC satellites. Removing the latter shifts the distance distribution outwards and the velocity distribution to lower values. The two shifts partially compensate each other in equation~\ref{eq:est}.

\begin{figure}[t]
\centering
\includegraphics[width=\columnwidth]{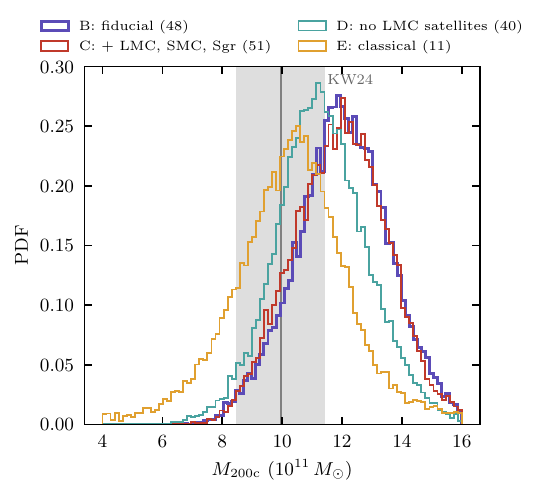}
\caption{Distributions of $\Mvir$ from the bootstrap resampling of the satellites combined with the Monte Carlo realizations of their measurement errors, for four of the samples of Table~\ref{tab:mass}. The numbers of satellites are given in parentheses. The gray band and line show the KW24 estimate and its uncertainty.}
\label{fig:mass}
\end{figure}

Table~\ref{tab:mass} lists the estimates for the six samples defined in Section~\ref{sec:samples} using the estimator of equation~\ref{eq:est} with the matched calibration of Section~\ref{sec:calib}. The $\delta_{\rm boot}$ in the table quotes rms of just the bootstrap resampling, while the distribution percentiles are measured for the combined distribution that takes into account uncertainties of satellite distances and velocities shown in Figure~\ref{fig:mass}. 

The estimate for the fiducial sample is 
\begin{equation}
\Mvir = \Mfid\pm\Mfiderr\,\times10^{12}\,\Msun.
\end{equation}
The uncertainty increases to $\pm\Mfiderrtot\times10^{12}\,\Msun$ if the \scatfid\% intrinsic scatter of the estimator is added in quadrature. This value is higher than the KW24 estimate of $(9.96\pm1.45)\times10^{11}\,\Msun$, and, as we discuss in detail in Appendix~\ref{sec:kw24}, the difference arises primarily from the recalibration of the estimator to match the radial distribution of the observed satellites. 

Note that the fractional uncertainties of $r_{\rm med}$ and $\sigthree$ are \frmed\% and \fsigtwo\%, respectively, which would give a mass uncertainty of \fMind\% if they were independent. The actual uncertainty is only \fMfid\%, because the two quantities are anticorrelated across the bootstrap resamples, with a correlation coefficient of $\rho=\rhors$. Resamples with a smaller median distance tend to have a larger velocity variance. This is the same compensation that makes the estimator relatively robust to the passage of the LMC (KW24), but in this case manifested in the anti-correlation of the $r_{\rm med}$ and $\sigma^2_{\rm 3D}$ variation of the bootstrap re-samples.  

All the samples that contain at least \NnoLMC\ satellites (A--D) give values within \maxdABCD\% of the fiducial one, well within the statistical uncertainty. Including the Magellanic Clouds and Sagittarius changes the estimate by $\dCfid\%$, and removing the probable LMC satellites changes it by $\dDfid\%$. 

The classical satellites alone, with the estimator calibration specifically matched to their radial distance distribution, give $\Mvir=1.12\pm 0.22\times 10^{12}\,\Msun$, consistent with the fiducial estimate. For such a small sample, the bootstrap distribution is skewed and its median lies below the point estimate (Table~\ref{tab:mass}). Adding the LMC, SMC, and Sagittarius to the classical satellites increases the estimate to $1.34\pm 0.23\times 10^{12}\,\Msun$, consistent with the larger samples.

The uncertainty of the estimate has barely decreased with respect to KW24, despite the large improvement in accuracy of the PMs in Gaia DR4. For the fiducial sample, the bootstrap error alone is $\Mfiderrboot\times10^{11}\,\Msun$, compared with $\Mfiderrbmc\times10^{11}\,\Msun$ when the measurement errors are included. The measurement errors therefore contribute only $\approx 0.56\times10^{11}\,\Msun$ in quadrature. With DR4 values, the precision of the estimate is limited by the number of satellites with measured 3D velocities and by the intrinsic scatter of the estimator, not by the precision of the astrometry.

%======================
\section{Discussion}
\label{sec:discussion}
%=======================

%----------------------------------------------------------------
\subsection{Comparison with recent estimates of the Milky Way's virial mass}
\label{sec:lit}
%----------------------------------------------------------------

\citet{DESI26} measured the mass of the MW with line-of-sight velocities measured for 10,036 RR~Lyrae and blue horizontal branch stars at Galactocentric distances of $\approx10$--95\,kpc in the DESI DR2 release and using tangential velocities estimated from Gaia DR3 PMs. The mass was estimated using four dynamical modeling methods calibrated on mock DESI surveys constructed from the Auriga simulations. The joint estimate, which combines results of all four methods, accounting for their biases and correlations, is $\Mvir=1.19^{+0.14}_{-0.12}\times10^{12}\,\Msun$, which differs from the estimate for the fiducial sample in this study by $\nsigDESI\sigma$.

The two estimates are largely independent. They use different tracers: field halo stars within $\approx95$\,kpc, from which the members of dwarf galaxies were removed, as opposed to satellites out to 300\,kpc. They also use different methods, calibrated on different simulations: equilibrium dynamical models calibrated on mock surveys, as opposed to a mass estimator calibrated on with the subhalo populations of MW-sized dark matter halos. Moreover, the DESI virial mass is an extrapolation of the mass profile constrained within $\approx80$\,kpc, whereas the estimator used in this study estimates the virial mass with the satellite sample directly.

\citet{DESI26} also note two caveats. First, $\approx75\%$ of the weight of their joint estimate comes from a single method; without it, they obtain $\Mvir=1.52^{+0.35}_{-0.30}\times10^{12}\,\Msun$. Second, neither their models nor their mocks include the perturbations induced by the LMC, which can bias equilibrium mass estimates by up to $\approx 20\%$ \citep[][KW24]{Erkal20}. The estimate in this study includes a correction of $\approx 21\%$ for this effect; without it, our estimate would be $\MnoLMCcorr\pm\MnoLMCcorrerr\times10^{12}\,\Msun$. The agreement between these two independent estimates, which use different tracers, methods, and simulations, favors $\Mvir\approx 1.1-1.4\times10^{12}\,\Msun$.

\begin{figure}[t]
\centering
\includegraphics[width=\columnwidth]{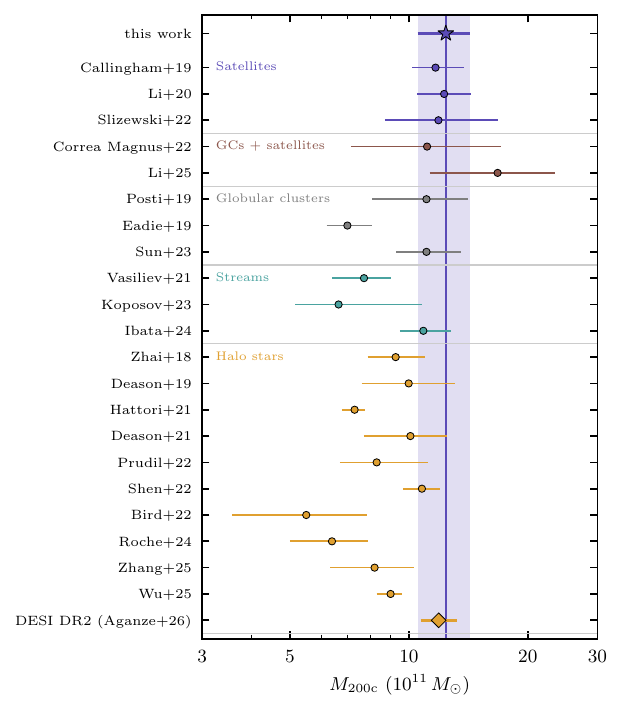}
\caption{Estimates of $\Mvir$ of the MW based on tracers of the outer halo, grouped by tracer: those published since 2019 with fractional uncertainties $\le30\%$, and six selected estimates with larger uncertainties or published earlier (see text). Estimates based on the rotation curve are discussed in the text but not shown, because they require a large extrapolation to $R_{\rm 200c}$. The values are those compiled by \citet[][their Fig.~14]{DESI26}, read off that figure. The diamond shows the DESI DR2 joint estimate, and the vertical line and band show our fiducial estimate and its uncertainty, which includes the intrinsic scatter of the estimator.}
\label{fig:lit}
\end{figure}

Figure~\ref{fig:lit} compares the estimate obtained in this work with the estimates from the compilation of recent measurements in \citet{DESI26}  that are based on tracers of the outer halo, were published since 2019, when Gaia DR2 PMs became available, and have fractional uncertainties $\le30\%$. We also show \Nlitextra\ other estimates based on tracers of the outer halo, which have larger uncertainties or were published in 2018 \citep{Zhai18,Slizewski22,CorreaMagnus22,Koposov23,Bird22,Li25}. These \Nlitsel\ estimates are based on satellites, globular clusters, stellar streams, and halo stars. Of these, \Nlitonesig\ are within $1\sigma$ of our estimate and \Nlittwosig\ within $2\sigma$, where $\sigma$ combines both uncertainties and includes the intrinsic scatter of our estimator.

Among the methods based on {\it satellite kinematics}, the estimates of \citet{Callingham19} and \citet{Li20}, based on distribution functions of satellite orbits calibrated with simulations, agree with ours within $\nsCallinghambj\sigma$ and $\nsLica\sigma$, while the estimate of  \citet{Slizewski22} agrees with $\nsSlizewskicc\sigma$. The estimate of \citet{CorreaMagnus22} that combined \textit{kinematics of globular clusters and satellites}, models both populations and accounts for the effect of the LMC, agrees with the estimate in this work within $\nsCorreaMagnuscc\sigma$, while the estimate of \citet{Li25} agrees within $\nsLicf\sigma$.
The estimates of \citet{PostiHelmi19} and \citet{Sun23} that used {\it kinematics of globular clusters} solely agree with ours within $\nsPostibj\sigma$ and $\nsSuncd\sigma$, whereas that of \citet{EadieJuric19} is lower by $\nsEadiebj\sigma$.

The virial mass estimate based on modeling of multiple {\it stellar streams} by \citet{Ibata24} agrees with the estimate obtained in this work within $\nsIbatace\sigma$, and the estimate by \citet{Koposov23} based on modeling of the Orphan--Chenab stream, and which accounts for the effect of the LMC, is lower by $\nsKoposovcd\sigma$. The virial mass estimate of \citet{Vasiliev21} which was based on modelling of the motions of the Sagittarius stream and LMC, is lower by $\nsVasilievcb\sigma$.

Finally, the estimates of the mass profile and virial based on the kinematics of 
\textit{halo stars} by \citet{Deason19,Deason21}, which accounted for the effect of the LMC, and \citet{Shen22} agree with the estimate in this work within $1\sigma$. The estimates of \citet{Zhai18}, \citet{Prudil22}, \citet{Zhang25}, and \citet{Wu25} are lower by $1.4-2.0\sigma$. The precise estimates of \citet{Hattori21} and \citet{Roche24}, and the estimate of \citet{Bird22}, are lower by $\nsHattoricb\sigma$, $\nsRochece\sigma$, and $\nsBirdcc\sigma$, respectively.

We do not show estimates based on the rotation curve in Figure~\ref{fig:lit}, because these estimate are based on the constraints of mass within $R\approx25-30\,\rm kpc$ of the halo center ($\lesssim 0.1R_{\rm 200c}$) and thus involve uncertain accounting for the baryonic effects on the mass profile and extrapolation of the mass profile out to the virial radius. We just briefly note that the rotation curve-based estimates that use conventional mass profile and baryon contraction models have values consistent with this work \citep[][within $\nsigRCCautun\sigma$ and $\nsigRCKarukes\sigma$ of this work, respectively]{Cautun20,Karukes20}, while the estimate of \citet{Zhou23} is lower than the estimate in this work by $\nsigRCZhou\sigma$. 

The rotation curve measured with Gaia DR3 declines beyond $R\approx15$\,kpc. Fitting it gives much lower virial masses of $\MRCJiao$ \citep{Jiao23} and $\MRCOu\times10^{12}\,\Msun$ \citep{Ou24}, which lie more than $5\sigma$ below our estimate and are inconsistent with the rest of the estimates in Figure~\ref{fig:lit}.
As discussed by \citet{DESI26}, this tension most likely reflects the extrapolation of a declining profile far beyond the radii where it is measured, together with possible systematic biases of the rotation curve at large radii, rather than a low mass of the halo. Tracers that reach the outer halo, such as satellites, avoid this extrapolation.

The estimates in Figure~\ref{fig:lit} differ in their definitions, their treatment of the LMC, and their reliance on the same Gaia astrometry. A formal average is therefore not meaningful. Nevertheless, two broad features stand out. Most of the estimates lie in the range $0.7-1.3\times10^{12}\,\Msun$, and the estimate in this work and other estimates based on satellite kinematics are at the upper end of this range, as is the recent estimate of DESI DR2 collaboration using halo stars. 

%------------------------------------------------
\subsection{Systematic uncertainties and caveats}
\label{sec:sys}
%------------------------------------------------

The virial mass estimator used in this study was calibrated on subhalos whose distance distribution is matched to that of the fiducial sample. Whether the satellites of the LMC, and the LMC itself, should be counted as tracers is not obvious, since the simulated satellite populations include the satellites accreted together with LMC analogs. Table~\ref{tab:mass} shows that including the LMC, SMC, and Sagittarius changes the result by $\dCfid\%$, and excluding the probable LMC satellites changes it by $\dDfid\%$. The latter sample is more sensitive to individual satellites. All eight LMC satellites lie at $r<50$\,kpc, so removing them moves the median distance into a sparsely sampled part of the distribution. 

The distances to the satellites used in this study have not been updated with DR4, and their uncertainties now dominate the error budget of the tangential velocities for most satellites. A common error in the distance scale is more important than the individual distance errors. Since both $r_{\rm med}$ and the tangential velocities scale with distance, a 2\% error in the distance scale changes the virial mass estimate by $\approx \dMDtwo\%$. The DR4 parallax of the LMC agrees within $1\sigma$ with its distances from the tip of the red giant branch \citep{CruzReyes26} and from RR~Lyrae \citep{Lengen26}. This agreement supports the distance scale on which most of the satellite distances are based, although only at the $\approx5\%$ level, which corresponds to $\approx13\%$ in mass. The parallax map also gives distances 2--5\% shorter than the eclipsing binaries \citep{GaiaLMC26}, for reasons that are not yet understood. If the satellite distances were overestimated by the same amount, correcting them would change our estimate by $\dMDEBtwo$ to $\dMDEBfive\%$. The connection is indirect, however, since the LVDB distances are not uniformly anchored to the LMC. The line-of-sight velocities of \Nuntied\ objects within 300\,kpc remain on the zero points of their original catalogs, which may be off by up to $\approx2\,\kms$ \citep{delPino26}, which is negligible compared with $\sigma_{\rm 3D}$.

The calibration of the $M_{\rm 200c}$ estimator based on matching radial distance distribution of observed satellites assumes that, at a given distance, the observed satellites have the same velocity distribution as the simulated subhalos. This holds if the detection of satellites depends on their distance and luminosity but not on their velocity. The calibration also inherits the limitations of the dissipationless Caterpillar simulations. In particular, they do not include the tidal effects of the Galactic disk, which deplete subhalos at small radii, where the matched samples give the most weight. The statistical uncertainty of the calibrated estimator normalization is only 1\%. However, the difference in normalization between the matched and unmatched calibrations, shows that the selection of the tracers matters at the 30\% level and thus cannot be neglected.

The LMC correction is another significant source of systematic uncertainty of the estimate presented here. It is derived from only two hosts with LMC analogs, and its individual values at $z\le0.04$ range from \flmcmin\ to \flmcmax, with a standard deviation of \sdflmc. The adopted value, $f_{\rm LMC}=\flmc\pm\eflmc$, thus carries an uncertainty of $\approx6\%$, but the true bias for the MW may lie anywhere within this range. Without the correction, the fiducial sample would give $\Mvir=\MnoLMCcorr\pm\MnoLMCcorrerr\times10^{12}\,\Msun$.

%==================================
\section{Summary and conclusions}
\label{sec:summary}
%==================================

We have recomputed the Galactocentric distances and 3D velocities of the MW satellites using the homogeneous line-of-sight velocities and the Gaia DR4 systemic proper motions of \citet{delPino26}. We use these distances and 3D velocities to derive an updated estimate of the virial mass of the Milky Way using the estimator presented in \citet{KW24}. Our main results and conclusions are the following.
\begin{enumerate}
\item We show that the mass estimator must be calibrated on simulated satellite samples that match the distance distribution of the observed satellite sample. Matching increases the calibration coefficient by a factor of \cratio, to $c'=\cprime\pm\ecprime$, and the correction for the LMC to $f_{\rm LMC}=\flmc\pm\eflmc$.
\item With this calibration, the virial mass estimate for the fiducial satellite sample is $\Mvir=\Mfid\pm\Mfiderr\times10^{12}\,\Msun$, or $\pm\Mfiderrtot$ including the intrinsic scatter of the estimator.
\item The estimate is robust at the $\lesssim\maxdABCD\%$ level to the definition of the satellite sample, to the treatment of the LMC and its satellites (see Table~\ref{tab:mass}), and to the solar frame parameters.
\item With the accuracy of the Gaia DR4 proper motions and existing accuracy of line-of-sight velocities, the measurement errors are no longer the limiting factor, and the uncertainty of the estimator is dominated by the finite number of satellites and uncertainty of the estimator calibration and correction for the LMC effect.
\end{enumerate}
 
The virial mass estimate presented here agrees within $\nsigDESI\sigma$ with the independent estimate of \citet{DESI26} from DESI DR2 halo stars, and with other estimates based on satellites. As discussed in Section~\ref{sec:lit}, it is 2.3--2.8$\sigma$ higher than several precise estimates based on halo stars, globular clusters, and rotation curves.

Rubin Observatory's Legacy Survey of Space and Time \citep{Ivezic19} is expected to increase the number of known MW satellites within 300\,kpc by a factor of $\approx 3-5$, mostly with faint and distant systems \citep{Nadler20,Manwadkar22,Tsiane2025}. It remains to be seen for what fraction of these systems it will be possible to measure sufficiently accurate distances, line-of-sight velocities, and proper motions.  The sampling uncertainty of the virial mass estimator used in this study decreases approximately as $N^{-1/2}$. Including the \scatfid\% intrinsic scatter, the total uncertainty of the fiducial estimate is $\errNfid\%$. It would decrease to $\errNhundred\%$ and to $\errNtwohundred\%$ if measurements of comparable accuracy existed for $N=100$ and $N=200$, respectively. The latter uncertainty is comparable to the intrinsic scatter of the estimator. 

To improve the accuracy further would require a better calibration of the estimator itself. Larger samples of simulated MW-sized hosts, including more hosts with LMC analogs and hydrodynamical simulations that capture the effect of the disk on the subhalo population, could potentially allow a better estimator calibration and reduce the uncertainty of the LMC correction, bringing the fractional accuracy of the mass estimate to better than $8\%$.

\section*{Acknowledgements}
The author was supported by National Science Foundation grant AST-2408267.
This work made use of the Local Volume Database \citep{Pace25} and of the systemic proper motions and line-of-sight velocities of \citet{delPino26}, which relied on the Gaia DR4 data. The author thanks Alexander Ji and the Caterpillar collaboration for providing halo tracks of the Caterpillar simulations used in this study. Analyses presented in this paper were greatly aided by the following free software packages: \texttt{NumPy} \citep{Harris20}, \texttt{pandas} \citep{McKinney10}, \texttt{Matplotlib} \citep{Hunter07}, and \texttt{Astropy} \citep{Astropy22}. We have also used the Astrophysics Data Service (\href{https://ui.adsabs.harvard.edu/}{ADS}) and the \href{https://arxiv.org}{arXiv} preprint repository extensively during this project and the writing of the paper.

Generative AI tools, primarily Claude Opus 5.5, were used as part of the work presented here. AI tools were used to propose and improve analysis code, refine visualizations of the data, and digitize previous measurements shown in Figure~\ref{fig:lit}. The AI model results were supervised and checked by the author at all stages, and the author takes full responsibility for the results. The text of the paper was written by the author with a partial assistance of AI.   

\section*{Data Availability}
The Jupyter notebook that performs the full analysis and produces all the figures, the tables, and the numbers quoted in the text, and the notebook that calibrates the estimator on the Caterpillar simulations, are available upon request from the author. The same applies to the machine-readable versions of Table~\ref{tab:sats} and of the object-by-object comparison with \citet{RW22}.
 Halo catalogs from the Caterpillar simulations are available at \href{https://www.caterpillarproject.org/}{\tt https://www.caterpillarproject.org/}.

\bibliographystyle{mnras}
\bibliography{mw_mass_dr4}

\appendix
%===================================================================
\section{Galactocentric positions and velocities of the satellites}
\label{app:table}
%===================================================================

Table~\ref{tab:sats} lists the Galactocentric distances and velocities of all the objects of \citet{delPino26} that have a systemic $v_{\rm los}$, together with the three additional satellites, as discussed in Section~\ref{sec:data}, in alphabetical order. The LMC, SMC, and Sagittarius dSph are listed separately at the bottom of the table. For each object, we also give the heliocentric distance, $D$, with its uncertainty. The uncertainty is computed from the distance-modulus uncertainty listed in the LVDB \citep{Pace25}, and is therefore asymmetric when given in kpc, as estimated from the Monte Carlo Gaussian samples of the distance modulus distribution.
For Carina we adopt the distance of \citet{delPino26} (Section~\ref{sec:data}). 

The uncertainties of the radial distance, $r$, radial velocty, $v_r$, tangential velocity, $v_t$, and 3D velocity, $v_{\rm 3D}$ are the 68th percentiles of the Monte Carlo distributions computed after resampling the uncertainties of the distance, line-of-sight and tangential velocities. The last column of Table~\ref{tab:sats} shows flags: u indicates a satellite not confirmed as galaxy in the LVDB, L indicates a probable LMC satellite, z indicates $v_{\rm los}$ measurement not tied to the common zero point of \citet{delPino26}, o indicates an object beyond 300\,kpc and thus not used in the virial nass estimates, $^\dagger$ marks LMC, SMC, and Sagittarius not in the \citet{delPino26} sample, for which LVDB values were used only in samples C and F. $^\ddagger$ marks Virgo IV that was not in the \citet{delPino26} sample with values from \citet{Wechsler26}. $^\S$ marks Pictor II, which is not in the \citet{delPino26} sample, for which LVDB values with pre-DR4 PMs were used (Section~\ref{sec:data}).

\begin{table*}
\centering
\scriptsize
\renewcommand{\arraystretch}{1.2}
\caption{Galactocentric distances and velocities computed from the Gaia DR4 systemic PMs and $v_{\rm los}$ of \citet{delPino26} (except where noted otherwise) and the LVDB distances, in alphabetical order.}
\label{tab:sats}
\begin{tabular}{lcccccl}
\toprule
Name & $D$ & $r$ & $v_r$ & $v_t$ & $v_{\rm 3D}$ & Flags \\
 & [kpc] & [kpc] & [km\,s$^{-1}$] & [km\,s$^{-1}$] & [km\,s$^{-1}$] & \\
\midrule
Antlia II & $124.2^{+5.3}_{-5.0}$ & $125.2\pm5.2$ & $58.5\pm0.6$ & $106.1\pm3.5$ & $121.2\pm3.1$ &  \\
Aquarius II & $107.7^{+3.5}_{-3.4}$ & $105.1\pm3.3$ & $51.2\pm2.7$ & $91.6\pm16.0$ & $104.9\pm13.5$ &  \\
Bo\"otes I & $66.4^{+2.5}_{-2.4}$ & $64.0\pm2.4$ & $95.3\pm0.6$ & $172.1\pm10.3$ & $196.7\pm9.0$ &  \\
Bo\"otes II & $41.7^{+1.2}_{-1.1}$ & $39.5\pm1.1$ & $-67.6\pm1.7$ & $340.1\pm13.5$ & $346.8\pm13.1$ &  \\
Bo\"otes III & $48.5^{+2.1}_{-2.0}$ & $47.5\pm2.0$ & $243.2\pm0.5$ & $87.6\pm14.2$ & $258.5\pm5.2$ &  \\
Bo\"otes V & $101.9^{+7.3}_{-6.8}$ & $100.7\pm7.1$ & $65.3\pm1.1$ & $92.4\pm14.0$ & $113.1\pm11.5$ & z \\
Canes Venatici I & $210.9^{+5.9}_{-5.7}$ & $210.6\pm5.9$ & $79.4\pm1.1$ & $143.2\pm10.9$ & $163.7\pm9.4$ &  \\
Canes Venatici II & $160.0^{+4.5}_{-4.4}$ & $160.6\pm4.5$ & $-97.6\pm2.0$ & $35.8\pm26.9$ & $103.9\pm13.2$ &  \\
Carina & $106.0\pm2.6$ & $107.6\pm2.6$ & $-2.5\pm0.2$ & $187.8\pm6.8$ & $187.9\pm6.8$ &  \\
Carina II & $37.4\pm0.4$ & $38.3\pm0.4$ & $208.6\pm1.3$ & $304.8\pm3.4$ & $369.4\pm2.9$ & L,z \\
Carina III & $27.8\pm1.3$ & $29.0\pm1.2$ & $37.8\pm3.4$ & $383.6\pm20.0$ & $385.5\pm19.9$ & L,z \\
Centaurus I & $117.7^{+3.9}_{-3.7}$ & $114.1\pm3.8$ & $-144.9\pm1.2$ & $103.2\pm12.0$ & $177.9\pm7.3$ &  \\
Columba I & $182.8^{+9.5}_{-9.0}$ & $187.3\pm9.4$ & $-41.4\pm2.0$ & $269.9\pm35.8$ & $273.1\pm35.6$ &  \\
Coma Berenices & $42.3^{+1.6}_{-1.5}$ & $43.5\pm1.5$ & $29.1\pm1.0$ & $261.1\pm8.9$ & $262.7\pm8.9$ &  \\
Crater II & $116.6^{+3.7}_{-3.6}$ & $115.5\pm3.6$ & $-84.2\pm0.4$ & $104.6\pm3.8$ & $134.3\pm3.0$ &  \\
DELVE 2 & $71.1^{+3.4}_{-3.2}$ & $69.3\pm3.2$ & $-28.2\pm2.0$ & $268.1\pm24.1$ & $269.6\pm23.9$ & L,z \\
Draco & $81.5\pm1.5$ & $81.5\pm1.5$ & $-92.0\pm0.3$ & $154.6\pm1.3$ & $179.9\pm1.2$ &  \\
Draco II & $21.6\pm0.5$ & $23.8\pm0.5$ & $-145.8\pm1.3$ & $300.7\pm4.3$ & $334.2\pm4.0$ &  \\
Eridanus II & $369.8^{+8.6}_{-8.4}$ & $371.7\pm8.4$ & $-72.4\pm1.8$ & $190.2\pm60.5$ & $203.5\pm56.3$ & z,o \\
Eridanus IV & $69.8^{+3.6}_{-3.4}$ & $76.3\pm3.5$ & $-143.1\pm1.6$ & $159.4\pm6.0$ & $214.1\pm4.2$ &  \\
Fornax & $142.6^{+3.2}_{-3.1}$ & $144.6\pm3.1$ & $-41.3\pm0.2$ & $133.9\pm8.0$ & $140.1\pm7.7$ &  \\
Grus I & $126.5^{+6.0}_{-5.7}$ & $122.7\pm5.8$ & $-189.8\pm1.7$ & $33.9\pm16.3$ & $192.8\pm3.8$ &  \\
Grus II & $55.2^{+2.6}_{-2.5}$ & $50.7\pm2.5$ & $-125.5\pm0.6$ & $179.2\pm18.7$ & $218.8\pm15.3$ & z \\
Hercules & $130.6^{+6.2}_{-5.9}$ & $125.1\pm6.0$ & $150.3\pm1.1$ & $132.7\pm11.3$ & $200.5\pm7.1$ &  \\
Horologium I & $79.4^{+3.7}_{-3.6}$ & $79.7\pm3.6$ & $-36.8\pm2.4$ & $207.5\pm18.9$ & $210.8\pm18.7$ & L \\
Hydra II & $151.4^{+7.9}_{-7.5}$ & $148.5\pm7.8$ & $126.8\pm1.9$ & $106.3\pm31.3$ & $165.4\pm21.5$ &  \\
Hydrus I & $27.5\pm0.5$ & $25.7\pm0.5$ & $-51.5\pm0.9$ & $368.4\pm9.5$ & $372.0\pm9.3$ & L \\
IC 10 & $769.1^{+10.7}_{-10.6}$ & $773.1\pm10.4$ & $-111.7\pm12.1$ & $221.4\pm31.6$ & $247.9\pm28.6$ & z,o \\
IC 1613 & $731.1^{+17.0}_{-16.6}$ & $733.7\pm16.7$ & $-166.8\pm12.1$ & $68.9\pm19.9$ & $180.5\pm13.7$ & z,o \\
Leo I & $258.2^{+9.7}_{-9.3}$ & $262.0\pm9.4$ & $169.5\pm0.4$ & $8.5\pm6.8$ & $169.7\pm0.8$ &  \\
Leo II & $208.9^{+5.9}_{-5.7}$ & $211.5\pm5.7$ & $22.7\pm0.6$ & $82.8\pm7.7$ & $85.8\pm7.4$ &  \\
Leo IV & $151.4^{+4.2}_{-4.1}$ & $151.9\pm4.1$ & $-1.2\pm2.4$ & $113.6\pm25.6$ & $113.6\pm25.6$ &  \\
Leo T & $413.1^{+15.5}_{-14.9}$ & $417.9\pm15.2$ & $-72.9\pm4.4$ & $516.5\pm206.9$ & $521.6\pm205.5$ & o \\
Leo V & $169.0^{+4.7}_{-4.6}$ & $169.8\pm4.6$ & $47.7\pm3.3$ & $78.5\pm53.6$ & $91.9\pm45.3$ &  \\
Leo VI & $111.2^{+3.6}_{-6.0}$ & $113.7\pm4.8$ & $121.9\pm2.3$ & $122.8\pm21.8$ & $173.1\pm14.8$ &  \\
NGC 6822 & $570.2^{+13.3}_{-13.0}$ & $563.2\pm12.8$ & $51.8\pm2.9$ & $57.7\pm10.6$ & $77.6\pm8.3$ & z,o \\
Pegasus IV & $90.0^{+1.3}_{-1.2}$ & $89.1\pm1.2$ & $-45.0\pm1.4$ & $128.4\pm10.8$ & $136.0\pm10.3$ &  \\
Phoenix & $409.3^{+41.6}_{-22.0}$ & $409.2\pm31.0$ & $-115.5\pm1.6$ & $92.5\pm32.9$ & $148.0\pm20.8$ & z,o \\
Phoenix II & $83.2^{+8.0}_{-7.3}$ & $80.2\pm7.7$ & $-48.9\pm5.5$ & $291.4\pm48.9$ & $295.4\pm48.1$ & L \\
Pictor II$^\S$ & $44.9^{+2.1}_{-2.0}$ & $45.6\pm2.1$ & $129.5\pm2.4$ & $257.4\pm20.3$ & $288.1\pm18.6$ & L,z \\
Reticulum II & $31.6^{+1.5}_{-1.4}$ & $33.0\pm1.4$ & $-102.6\pm0.9$ & $224.1\pm19.1$ & $246.5\pm17.4$ & L \\
Sagittarius II & $64.0^{+3.0}_{-2.9}$ & $57.0\pm3.0$ & $-107.6\pm0.9$ & $185.5\pm14.1$ & $214.4\pm12.5$ & u \\
Sculptor & $84.0^{+1.6}_{-1.5}$ & $84.0\pm1.6$ & $74.4\pm0.2$ & $169.5\pm1.7$ & $185.2\pm1.6$ &  \\
Segue 1 & $22.9^{+2.2}_{-2.0}$ & $27.8\pm2.0$ & $121.5\pm1.0$ & $221.1\pm39.6$ & $252.2\pm34.6$ &  \\
Segue 2 & $36.5\pm2.4$ & $42.4\pm2.4$ & $61.8\pm1.4$ & $145.1\pm9.2$ & $157.7\pm8.9$ &  \\
Sextans & $85.9^{+4.0}_{-3.9}$ & $88.9\pm4.0$ & $78.4\pm0.4$ & $209.9\pm4.4$ & $224.1\pm4.1$ &  \\
Triangulum II & $28.4^{+1.5}_{-1.4}$ & $34.7\pm1.4$ & $-257.9\pm1.7$ & $153.8\pm3.3$ & $300.3\pm2.4$ &  \\
Tucana II & $56.2^{+5.4}_{-4.9}$ & $52.5\pm5.0$ & $-179.9\pm1.4$ & $204.1\pm30.7$ & $272.1\pm23.1$ &  \\
Tucana III & $22.9^{+1.1}_{-1.0}$ & $21.1\pm1.0$ & $-229.2\pm0.6$ & $66.3\pm1.9$ & $238.6\pm0.7$ & u,z \\
Tucana IV & $47.0^{+4.1}_{-3.7}$ & $44.5\pm3.8$ & $-96.8\pm1.5$ & $181.6\pm32.0$ & $205.8\pm28.0$ & z \\
Tucana V$^\S$ & $55.0^{+5.6}_{-5.1}$ & $51.8\pm5.3$ & $-161.9\pm2.2$ & $167.0\pm27.5$ & $232.6\pm20.0$ & z \\
Ursa Major I & $97.3^{+6.0}_{-5.7}$ & $101.9\pm5.7$ & $-0.9\pm1.3$ & $139.3\pm19.3$ & $139.3\pm19.3$ &  \\
Ursa Major II & $34.7^{+2.1}_{-2.0}$ & $40.8\pm2.1$ & $-61.8\pm1.4$ & $291.1\pm22.6$ & $297.6\pm22.0$ &  \\
Ursa Major III & $10.0^{+1.0}_{-0.9}$ & $14.5\pm0.8$ & $88.1\pm3.2$ & $281.5\pm3.7$ & $294.9\pm4.2$ & u \\
Ursa Minor & $70.2^{+3.6}_{-3.5}$ & $72.1\pm3.5$ & $-74.7\pm0.4$ & $148.4\pm1.5$ & $166.1\pm1.4$ &  \\
Virgo IV$^\ddagger$ & $56.0^{+4.0}_{-3.7}$ & $51.0\pm3.7$ & $123.2\pm1.8$ & $163.2\pm12.0$ & $204.5\pm9.8$ & z \\
Willman 1 & $38.0^{+7.7}_{-6.4}$ & $42.7\pm6.9$ & $15.5\pm1.8$ & $148.0\pm5.0$ & $148.8\pm5.0$ &  \\
\midrule
LMC$^\dagger$ & $49.6^{+0.6}_{-0.5}$ & $49.1\pm0.5$ & $68.2\pm3.8$ & $312.7\pm6.7$ & $320.1\pm6.7$ &  \\
Sagittarius$^\dagger$ & $26.3^{+1.9}_{-1.8}$ & $18.6\pm1.8$ & $143.2\pm2.0$ & $277.6\pm18.0$ & $312.3\pm16.3$ &  \\
SMC$^\dagger$ & $62.1^{+1.6}_{-1.5}$ & $59.6\pm1.5$ & $-6.8\pm0.9$ & $248.8\pm11.0$ & $248.9\pm11.0$ &  \\
\bottomrule
\end{tabular}

\end{table*}

%===========================================
\section{Comparison with the KW24 estimate}
\label{sec:kw24}
%===========================================

KW24 used the Galactocentric distances and velocities listed in Table~1 of \citet{RW22} and virial mass estimator that was calibrated on subhalo samples that did not match the radial distance distribution of observed satellites used for the MW $M_{\rm 200c}$ estimate. Here we compare them with the distances and velocities used in this study object by object, and recompute the KW24 estimate step by step to separate the effects of the estimator calibration, the solar frame, the satellite sample, and the new data.
%------------------------------------------
\subsection{Distances and velocities}
%-----------------------------------------

The radial velocities of \citet{RW22} are reproduced exactly with the pre-v4.0 default Galactocentric frame of Astropy ($R_0=8.3$\,kpc, solar velocity $(11.1,232.24,7.25)\,\kms$), together with their listed PMs and heliocentric distances. Their tangential velocities, however, were taken from \citet{McConnachie20}, where different solar parameters were adopted. The radial and tangential components of their 3D velocities were therefore computed in different solar frames.

For \NMVbad\ of the 44 objects in their table, the listed $v_t$ differs by more than $15\,\kms$ from the value implied by their PMs and distances in the frame of their $v_r$. The most extreme case is Tucana~III, whose listed $v_t=126\,\kms$ compares with $\TucIIIvtrecon\,\kms$ implied by its listed PM. The uncertainties of \citet{RW22} also omit the systematic errors of the PMs and, for $v_t$, the uncertainty of the distance. Their $v_r$ uncertainties reflect only the uncertainty of $v_{\rm los}$, and three of their $v_t$ uncertainties are listed as zero.

To compare the two tables, we reconstruct the heliocentric distance and $v_{\rm los}$ adopted by \citet{RW22} for each object. These are the values that reproduce their $r$ and $v_r$ in the pre-v4.0 frame with their PMs. We then change, one at a time, the frame, the distance, the PM, and $v_{\rm los}$ to the solar frame adopted in this study, which decomposes each difference into these four contributions.

\begin{figure*}[t]
\centering
\includegraphics[width=0.85\textwidth]{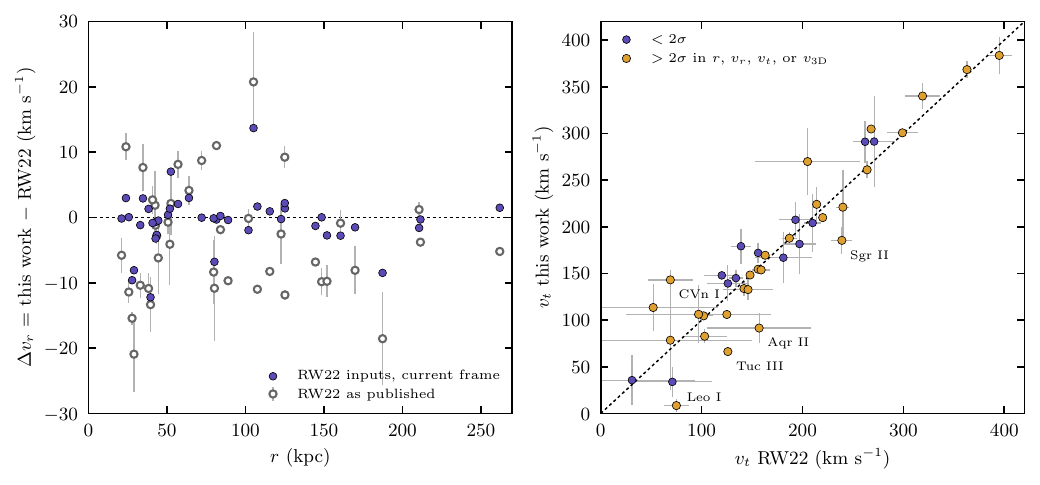}
\caption{Comparison of our Galactocentric velocities with those of \citet{RW22} used by KW24, for the \Ncommon\ objects in both works. {\it Left panel:\/} difference of radial velocities listed by \citet{RW22} (open circles) and the values recomputed from their inputs in the frame adopted here (filled circles) as a function of Galactocentric distance. The panel shows that most of the difference in radial velocities arises due to the different solar frames used. {\it Right panel:} comparison of the tangential velocities; orange symbols mark the objects that differ by more than $2\sigma$ in at least one of $r$, $v_r$, $v_t$, or $v_{\rm 3D}$. The dotted line is the one-to-one relation.}
\label{fig:rw22}
\end{figure*}

Of the \Ncommon\ objects in both tables, \Nsigdiff\ differ by more than $2\sigma$ in at least one of $r$, $v_r$, $v_t$, or $v_{\rm 3D}$, where $\sigma$ combines the uncertainties of both works. Figure~\ref{fig:rw22} shows the differences. The change of frame alone shifts $v_r$ by \dvrframemin\ to \dvrframemax\,$\kms$, and by more than $5\,\kms$ for \Nframefive\ objects. Since the quoted uncertainties of $v_r$ are often $\lesssim1\,\kms$, this shift is responsible for most of the significant differences. Once the frame is made consistent, the residual differences of $v_r$ are mostly a few $\kms$ and arise from revised line-of-sight velocities. The largest differences are for Bo\"otes~II ($-12\,\kms$), Aquarius~II ($+9\,\kms$), Segue~1, and Columba~I ($-6\,\kms$).
The differences of $v_t$ arise mainly due to the updated DR4 PMs. The largest difference is for Leo~I, whose $v_t$ decreases from \LeoIvtold\ to $\LeoIvt\,\kms$ and whose $v_{\rm 3D}$ decreases from \LeoIvthreeold\ to $\LeoIvthree\,\kms$. Its $\mu_\delta$ changed by $-0.06$\,mas\,yr$^{-1}$, which \citet{delPino26} attribute to an offset of the DR3 reference frame in this region of the sky. The DR4 PMs also increase $v_t$ of Canes~Venatici~I by $65\,\kms$, and they change $v_t$ of Aquarius~II, Columba~I, and Leo~IV by similar amounts, although within the large uncertainties of the tangential velocities used in \citet{RW22}.
Revised distances account for the remaining large differences for Sagittarius~II (70 to 64\,kpc), Sextans (95 to 86\,kpc), Leo~II (233 to 209\,kpc), Antlia~II (132 to 124\,kpc), and Ursa~Minor (76 to 70\,kpc). These changes reduce both $r$ and $v_t$.

The DESI Milky Way Survey now provides an independent check of the adopted line-of-sight velocities. The DESI DR1 stellar catalogue \citep{Koposov26} contains velocities for thousands of member stars of dwarf galaxies. \citet{Ding25} identified 155 members of Draco and obtained a systemic velocity of $\vDraDESI\,\kms$, compared with $\vDradP\,\kms$ adopted here ($\nsigDra\sigma$). \citet{SestitoKobayashi26} confirmed DESI members in 15 Local Group systems, including Draco, Sextans, Leo~I, Hercules, Bo\"otes~II and III, Canes~Venatici~I and II, Coma~Berenices, and Ursa~Major~I and II. They found systemic velocities and dispersions consistent with previous work, and for Sextans they obtained $\vSexDESI\,\kms$, compared with $\vSexdP\,\kms$ adopted here ($\nsigSex\sigma$). Replacing the adopted values of Draco and Sextans with the DESI values changes the fiducial $M_{\rm 200c}$ estimate by $\dMdesi\%$.

\citet{SestitoKobayashi26} also report the first systemic velocity of DES~J0225+0304, $-150\pm7\,\kms$ from two stars. This object is not in the DR4 sample of \citet{delPino26} and is not a confirmed galaxy, so it would not enter our fiducial sample. Even if it were included, at its Galactocentric distance of $\approx\rJ$\,kpc, any signed 3D velocity between $-400$ and $+400\,\kms$ would change the fiducial estimate by only $\dMJmin\%$ to $\dMJmax\%$. DESI has also provided the systemic velocity of the newly discovered Virgo~IV \citep{Wechsler26}, which is included in our sample (Section~\ref{sec:data}). However, none of the five satellites within 300\,kpc that lack a systemic $v_{\rm los}$ (Section~\ref{sec:data}) has been observed by DESI so far.

%-------------------------------------
\subsection{Virial mass estimate}
\label{sec:kw24_estimate}
%-------------------------------------

\begin{table}[t]
\centering
\caption{Step-by-step recomputation of the $M_{\rm 200c}$ estimate with different data and $M_{\rm 200c}$ estimator calibration (see \S~\ref{sec:kw24_estimate}). }
\label{tab:rw22}
\footnotesize\setlength{\tabcolsep}{3.5pt}
\begin{tabular}{lrrcc}
\toprule
Step & $N$ & $r_{\rm med}$ & $\sigma_{\rm 3D}$ & $M_{\rm 200c}$ \\
 & & [kpc] & [km\,s$^{-1}$] & [$10^{11}\,M_\odot$] \\
\midrule
RW22, KW24 mass calibration & 44 & 81.7 & 216.5 & $9.91\pm1.34$ \\
\midrule
RW22, distance-matched mass calibration & 44 & 81.7 & 219.0 & $12.09\pm1.63$ \\
RW22 converted to the same frame & 44 & 81.7 & 220.4 & $12.25\pm1.68$ \\
using updated LVDB distances & 41 & 79.7 & 223.9 & $12.34\pm2.00$ \\
using updated DR4 PMs & 41 & 79.7 & 225.6 & $12.53\pm2.04$ \\
using updated $v_{\rm los}$ of del Pino & 41 & 79.7 & 223.2 & $12.26\pm2.06$ \\
\midrule
this work, sample A & 51 & 76.3 & 225.5 & $11.98\pm1.56$ \\
this work, B (fiducial) & 48 & 80.0 & 224.1 & $12.40\pm1.52$ \\
\bottomrule
\end{tabular}

\end{table}

Table~\ref{tab:rw22} lists the estimate of the virial mass $M_{\rm 200c}$ with different distance and velocity measurements and different calibrations of the mass estimator. The columns describe the choices made for the mass estimate, the number of observed satellite galaxies used in the estimate, the median Galactocentric distance of the sample, the 3D velocity dispersion computed using 3D velocities with the sign of their radial velocity, and the $M_{\rm 200c}$ estimate.The first row uses the velocities as given in \citet{RW22} with the KW24 calibration of the mass estimator ($c'=1.226$, and $10\%$ correction for the LMC effect).  All other rows use the distance distribution matched calibration of the estimator described in Section~\ref{sec:calib}. Each step changes one ingredient with respect to the previous one. The uncertainties of $M_{\rm 200c}$ are from the bootstrap resampling of the satellites at fixed velocities, as in KW24. Successive steps use largely the same satellites, so the differences between them are much smaller than these uncertainties. 
With the velocities of \citet{RW22} and the KW24 calibration, we obtain $\Mvir=\MKWrepro\pm\MKWreproerr\times10^{11}\,\Msun$, which reproduces the value of $9.96\pm1.45\times10^{11}\,\Msun$ published in KW24 to $\dMKWrepro\%$. The small difference arises because KW24 quoted the mean of bootstrap realizations perturbed by the measurement errors, rather than the estimate evaluated on the data.

With the distance-matched calibration of the mass estimator, the same velocities give $\Mvir=\MRWpub\pm\MRWpuberr\times10^{11}\,\Msun$. The recalibration alone thus raises the KW24 estimate by \dMrecal\%. This change combines the factor of \cratio\ in $c'$ and the larger LMC correction ($\flmc$ instead of 1.1). Recomputing all the velocities consistently in the frame adopted here changes the estimate by a further $\dMframe\%$.

Restricting the sample to the objects in common with our sample changes the estimate by $\dChcommon\%$. This step removes \RWonlylist, which are not in our sample. The new distances, PMs, and line-of-sight velocities then change it by $\dChdist\%$, $\dChpm\%$, and $\dChvlos\%$, respectively. Adding the \NnotRW\ satellites with 3D velocities that were not in the sample of \citet{RW22} (\notRWlist) gives our samples A and B.

Each change of the data thus alters the estimate by $\le5\%$, much less than its statistical uncertainty, and the changes partially cancel. The estimator is robust to the revisions of the data and to the inconsistencies of the earlier compilation, including the large change in the velocity of Leo~I. The difference between our estimate and that of KW24 is due almost entirely to the difference in the calibration of the mass estimator.

\end{document}